\documentclass[aps,prl,reprint, longbibliography,noeprint, superscriptaddress]{revtex4-2}

\usepackage{lipsum}
\usepackage{siunitx}
\DeclareSIUnit\gauss{G}
\usepackage{amsmath,bm}
\usepackage{dsfont}
\usepackage[normalem]{ulem}
\usepackage{amsbsy}
\usepackage{amssymb}
\usepackage{mathptmx, textcomp}
\usepackage{color}
\usepackage{braket}
\usepackage{graphicx}
\usepackage{textcomp}
\usepackage{notes2bib}
\usepackage{textcomp}
\usepackage{mwe}
\usepackage{siunitx}
\usepackage{physics}
\usepackage{filecontents}
\usepackage{soul}
\definecolor{bl}{rgb}{0, .1, .6}
\usepackage[colorlinks=true, citecolor = bl, linkcolor = bl, urlcolor=bl, pdfborder={0 0 0}]{hyperref}
\definecolor{giu}{RGB}{255,165,0}
\definecolor{nath}{RGB}{160,100,250}
\definecolor{theo}{RGB}{50,200,60}

\usepackage{amsmath}
\usepackage{graphicx}

\definecolor{giu}{rgb}{1,0.7,0.7}

\begin{document}
\title{Light-assisted collisions between two dysprosium atoms in optical tweezers}

\author{Giulio Biagioni} \email{giulio.biagioni@institutoptique.fr}
\affiliation{Universit\'e Paris-Saclay, Institut d'Optique Graduate School, CNRS, 
Laboratoire Charles Fabry, 91127, Palaiseau, France}
\author{Nathan Bonvalet}
\affiliation{Universit\'e Paris-Saclay, Institut d'Optique Graduate School, CNRS, 
Laboratoire Charles Fabry, 91127, Palaiseau, France}
\author{Théo Dardier}
\affiliation{Universit\'e Paris-Saclay, Institut d'Optique Graduate School, CNRS, 
Laboratoire Charles Fabry, 91127, Palaiseau, France}
\author{Damien Bloch}\altaffiliation{Present address: Institute of Science and Technology Austria (ISTA), Am Campus 1, 3400 Klosterneuburg, Austria}
\affiliation{Universit\'e Paris-Saclay, Institut d'Optique Graduate School, CNRS, 
Laboratoire Charles Fabry, 91127, Palaiseau, France}
\author{Britton Hofer}\altaffiliation{Present address: Institute of Physics and Center for Quantum Science and Engineering, Ecole Polytechnique F\'ed\'erale de Lausanne (EPFL),
Lausanne, Switzerland}
\affiliation{Universit\'e Paris-Saclay, Institut d'Optique Graduate School, CNRS, 
Laboratoire Charles Fabry, 91127, Palaiseau, France}
\author{Antoine Browaeys}
\affiliation{Universit\'e Paris-Saclay, Institut d'Optique Graduate School, CNRS, 
Laboratoire Charles Fabry, 91127, Palaiseau, France}
\author{Igor Ferrier-Barbut}
\email{igor.ferrier-barbut@institutoptique.fr}
\affiliation{Universit\'e Paris-Saclay, Institut d'Optique Graduate School, CNRS, 
Laboratoire Charles Fabry, 91127, Palaiseau, France}

% In its simplest version, a LAC event happens when one electronic excitation enables the resonant dipole-dipole interaction between two atoms, through some molecular state. The two atoms attract and gain kinetic energy through the molecular potential. After release of the excitation, if the kinetic energy is larger than the trap depth, both atoms are expelled from the trap.

\begin{abstract}
We study light-assisted collisions between dysprosium atoms driven by red-detuned light on the narrow \SI{626}{\nano m} intercombination transition. By merging exactly two atoms into a single optical tweezer and driving a closed two-level transition, we prepare a minimal system in which the two-body dynamics can be measured without atom-number fluctuations. We measure the two-body loss rate as a function of detuning and reproduce it quantitatively without free parameters with Monte Carlo simulations of the atomic trajectories that include dipole–dipole interactions, photon recoil and spontaneous emission. We find that the excitation occurs at interatomic distances smaller than the optical wavelength, where the superradiant and subradiant character of the excited pair states must be taken into account. These results show that light-assisted collisions can be quantitatively described and can be a testbed for super and subradiance. 
\end{abstract}

\maketitle

When neutral atoms are confined in optical traps, a near-resonant laser beam can induce losses of pairs of atoms, known as light-assisted collisions (LACs) \cite{Sc01, Sc02, We99}. Their understanding and implementation are crucial for quantum simulators and quantum computing setups, as they enable the single-atom loading of tweezer arrays and, together with dynamical trap rearrangement, permit the bottom-up preparation of quantum many-body systems \cite{Ba16, En16, Br20, Ka21}. They also limit the maximum density in magneto-optical traps (MOTs) \cite{We99}, and restrict fluorescence imaging in quantum gas microscopes to the parity-projected states of 0 or 1 atom per site \cite{Ba09,Sh10}.\par
Seminal works demonstrated the efficacy of LACs and characterised their dynamics in alkali atoms \cite{Sc01, Gr10, Fu12}. LACs have since been studied in different regimes and with other atomic species. In particular, blue-detuned LACs have been used to increase single-atom loading above the $50\,\%$ limit set by pairwise losses, both in alkalis and alkaline earth-like atoms \cite{Gr10, Le15, Br19, Je22, Hu23, Mu25, Zh26}. With multi-electron atoms \cite{Dr17, Co18, No18, Sa19, Bl23, Gr24}, LACs are usually induced with narrow transitions, whose linewidth $\Gamma$ is of the same order as the trapping frequencies $\omega$. The LAC dynamics is then much slower than for alkali atoms, and the internal and external degrees of freedom evolve with comparable timescales \cite{Gr26}. \par
To obtain a quantitative understanding of the LAC process, it is useful to control the initial atom number in the tweezer \cite{So13}. This can be done by deterministically preparing two atoms in the same trap through merging of pre-assembled single-occupied traps. This technique has been used with rubidium to study the role of the hyperfine spectrum on collisions \cite{Pa25}, as well as to form ground-state molecules \cite{Zh20, Ru23}. Here, we perform a comprehensive characterization of red-detuned LACs between two dysprosium atoms on the intercombination transition at \SI{626}{nm}. Its narrow linewidth allows us to isolate a two-level system, facilitating the comparison with theory. Moreover, we prepare exactly two atoms in the same trap and induce LACs between them. We simultaneously measure single- and two-atom dynamics subject to the same quasi-resonant light, thus extracting independently one- and two-body loss rates. By varying the LAC beam detuning $\Delta$, we find a maximum in the two-body loss rate at $\Delta \sim -0.7\,\Gamma$, which sets the optimal detuning for fast LACs. An important question is whether the collective nature of the molecular states (super- and subradiant) plays a role in the LAC dynamics. This point has never been quantitatively investigated in the context of LACs, while subradiance has been observed in the spectroscopy of photoassociated molecules \cite{Ta12, Gu14}. In our regime $\hbar|\Delta| \sim \hbar\Gamma \ll U$, with $U$ the trap depth, we find that LACs occur at interatomic distances smaller than the reduced wavelength ($kr \lesssim 1$), where the superradiant nature of the excited pair becomes important. We thus extend the Gallagher-Pritchard model \cite{Ga89} to include the superradiant and subradiant character of the molecular potential, and we find quantitative agreement between semi-classical Monte Carlo simulations and experimental data. Our findings show that superradiance quantitatively affects the two-body loss rates in LACs. 
% \ifb{Removed one sentence.}
% Thanks to the isolation of a closed two-level transition and the deterministic preparation of two atoms per trap, dysprosium on its narrow intercombination line provides a clean platform to identify this effect, 
% which is expected to be relevant for LACs in other atomic species as well. 
Finally, we discuss the role of $2 \rightarrow 1$ collisions, in which only one of the two atoms is lost. \par

%Our findings extend the comprehension of LACs to dysprosium in optical tweezers, and will allow further characterizations of controlled light-matter interactions for even narrower transitions \cite{Bi25} or with three-level excitation schemes in the blue-detuned region \cite{Je22, Mu25}. \par

\begin{figure}
    \centering
    \includegraphics[width=\linewidth]{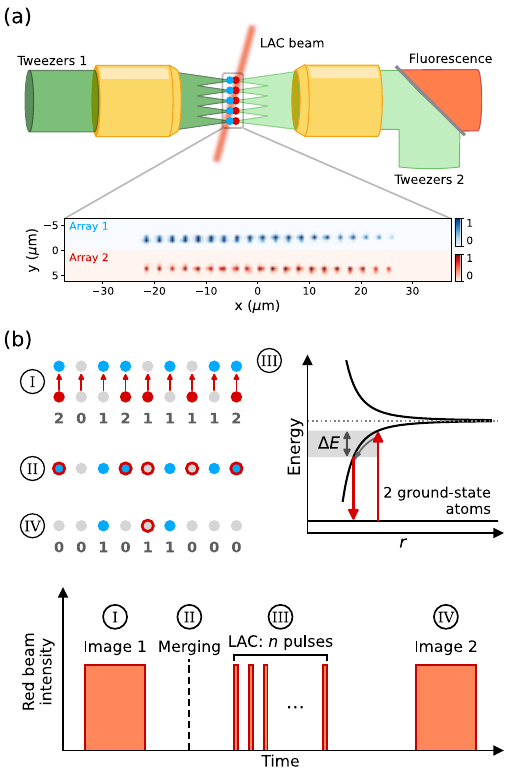}
    \caption{Illustration of the experiment. a) We load two independent, one-dimensional tweezer arrays at \SI{532}{\nano m} composed of 20 traps each. The arrays are produced by two AODs and focused by two different high-NA objectives. The inset shows the average fluorescence of atoms simultaneously loaded and imaged in the two arrays. b) Procedure to characterize the LACs, see the main text.}
    \label{fig:Fig1}
\end{figure}

\textit{Experiment - } The experiment starts by loading two independent, one-dimensional tweezer arrays of 20 traps each with single $^{162}$Dy atoms \cite{Bl23, Ho25}. We isolate a two-level system composed of the two lowest Zeeman states of the ground ($G=4f^{10}6s^{2}(^{5}I_8),\,J=8$) and excited ($E=4f^{10}(^{5}I_8)6s6p(^3P_1),\,J=9$) manifolds, $\ket{g} = \ket{G, m_J = -8}$ and $\ket{e} = \ket{E, m_J = -9}$, respectively. The intercombination transition connecting $\ket{G}$ to $\ket{E}$ has $\lambda =$ \SI{626}{\nano m} and $\Gamma = 2\pi\times$ \SI{135}{\kilo Hz}. The atoms are initially prepared in the $\ket{g}$ state just after loading from the MOT. We focus two tweezer arrays with two microscope objectives (NA = 0.7) facing each other, see Fig.\,\ref{fig:Fig1}. Both polarizations are set to the magic condition required for imaging \cite{Bl24}: during LACs, the ground and excited trapping potentials are identical, simplifying the analysis. We induce LACs using the imaging beam, addressing the $\sigma^-$ transition $\ket{g}\rightarrow\ket{e}$. Only these two levels are involved in the LACs dynamics, as the transition is closed and the $\pi$ transition from $\ket{g}$ to $\ket{E, m_J = -8}$ is strongly off-resonant even at low magnetic fields (detuned by $\approx47$ $\Gamma$ from the $\sigma^-$ transition at $B =$ \SI{3.5}{G}). \par

The experimental procedure to characterize LACs is exemplified in Fig.\,\ref{fig:Fig1}(b). We take a first picture (Image 1) and label the occupancy (0 or 1) of each trap in the two arrays (I). We then move array 2 to overlap the two arrays and ramp down the traps of array 2, merging all the atoms in array 1 (II). We characterized the transfer process independently 
%for the two arrays.
by initally loading only a single array.
When only array 2 is loaded, we measure a large transfer fidelity $>95$ \% to array 1, but also significant heating. Through release and recapture, we measure a temperature $T_2 =$ \SI{30}{\micro K}. On the other hand, when loading only array 1 and overlapping array 2, we find $T_1 =$ \SI{6}{\micro K} \footnote{We estimate that thermalization of the two atoms via ground state collisions should occur over 10s of ms, so the initial temperatures during LACs are unaffected by the presence of the other atom.}. After merging, we switch on the \SI{626}{\nano m} beam and induce LACs (III). To measure the atom number versus illumination time, we exploit the fact that LACs happen on a rather slow timescale of a few ms on the narrow transition. We can then resolve the time dynamics of the collisions by applying the LACs beam stroboscopically with pulses of \SI{500}{\micro s} duration each. This time is short enough that the average number of collected photons per pulse is proportional to the atom number, and so we can track the mean atom number versus illumination time. We measure losses over \SI{15}{\milli s}, obtained with a train of 30 short LACs pulses. Finally, we take a normal image (Image 2) at the end of the process (IV).  From Image 1 and Image 2, we post-select the dataset according to the initial (2, 1 or 0) and final (1 or 0) atom number. We employ the $0 \rightarrow 0$ and $1 \rightarrow 1$ subgroups to calibrate the mean number of photons from the background $N_{\text{ph}}^0$ and from a single atom $N_{\text{ph}}^1$. We then transform the mean photon number $\langle N_{\text{ph}} \rangle$ into the mean atom number $\langle N \rangle$ as $   \langle N \rangle = (\langle N_{\text{ph}} \rangle-N_{\text{ph}}^0 ) / N_{\text{ph}}^1$.
We perform a different calibration for each $\Delta$ and $s$. Assuming that after 15 ms all the LACs events have already happened, the $2 \rightarrow 0$ subgroup contains the full LAC dynamics. We first post-select the data to disregard $2\rightarrow1$ events corresponding to either merging errors or genuine $2\rightarrow1$ collisions, which we will discuss later.\par

\begin{figure}
    \centering
    \includegraphics[width=1\linewidth]{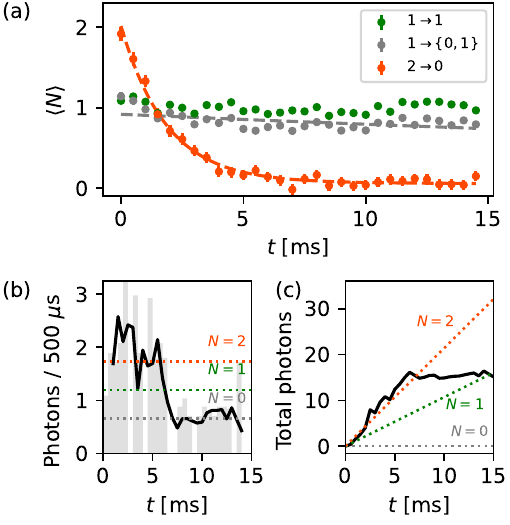}
    \caption{Measurement of the LAC rate. a) $\langle N \rangle$ versus the LAC illumination time, for $\Delta = -1.2$ $\Gamma$. Red (green) points correspond to $2 \rightarrow 0$ ($1 \rightarrow 1$) post-selections. The red dashed line is a fit with Eqs. \ref{Eq:rate_model}. The green points calibrate the number of photons scattered by a single atom. The gray points are without post-selection on the final image ($1 \rightarrow \{0,1\}$), so they include single-atom losses. The gray dashed line is an exponential fit to extract the one-body loss rate $\alpha$. b) Single-shot histogram of the number of collected photons versus time for $\Delta = -0.3 \,\Gamma$. The black line is a moving average over \SI{2}{\milli s} intervals. The horizontal lines come from a calibration of the averaged signal, as in panel a). A collision happens after $t\approx$ \SI{7}{\milli s}. c) Total number of photons collected after a time $t$, minus the background.}
    \label{fig:Fig2}
\end{figure}

In Fig.\,\ref{fig:Fig2}, we show the results of this protocol for a specific detuning of the LAC beam $\Delta = -1.2$ $\Gamma$ and saturation parameter $s=1.2 \pm 0.2$ \footnote{We calibrate the detuning $\Delta$ with a spectroscopy performed in free flight as in \cite{Ho25}. For the saturation parameter $s$, we measure a Rabi oscillation with $\Delta=0$ and full power, and we extrapolate $s$ at the power used for the LACs.}. Red points in Fig.\,\ref{fig:Fig2}(a) display the $2 \rightarrow 0$ data, corresponding to LACs events. The gray points are instead the $1 \rightarrow \{0,1\}$ data, which contain information on the one-body loss rate. Closer to resonance, the number of collected photons is large enough to detect collisions in single shots. In Fig.\,\ref{fig:Fig2}(b-c), for example, we show an event corresponding to a collision at $t \approx $ \SI{7}{\milli s}.\par
\begin{figure}
    \centering
    \includegraphics[width=1\linewidth]{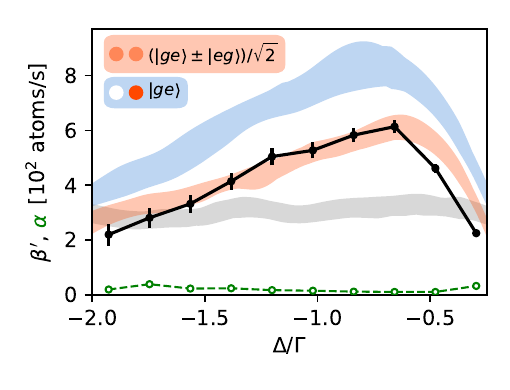}
    \caption{Two-body loss rate $\beta '$ versus detuning. Black dots are experimental data. The colored bands are Monte-Carlo simulations including: collective excitation to the superradiant and subradiant eigenmodes of the atom-light system (red); independent excitation of one of the two atoms (blue); independent excitation and no Doppler cooling (gray). The thickness of the bands corresponds to the experimental uncertainty on the saturation parameter $s = 1.2 \pm 0.2$. Open green dots are the experimental one-body loss rates $\alpha$. The dashed line is a guide to the eye.}
    \label{fig:Fig3}
\end{figure}

To extract the loss rates, we fit the data with a rate equation model computing the mean atom number as $\langle N \rangle (t) = \sum_{i=0}^2 iP_i (t)$, where $P_i(t)$ is the probability of having $i$ atoms left at time $t$. The probabilities $P_i$ are calculated from the equations
\begin{equation}\label{Eq:rate_model}
\begin{aligned}
\frac{dP_2}{dt} &= -\beta'P_2 -2\alpha P_2 \\
\frac{dP_1}{dt}  & = -\alpha P_1 + 2\alpha P_2\\
\frac{dP_0}{dt}  & = \beta'P_2  +\alpha P_1,
\end{aligned}
\end{equation}
where $\beta '$ and $\alpha$ are the two- and one-body loss rates, respectively. Since we can isolate the one- and two-body cases in the experiment, we first fit the $1 \rightarrow \{0,1\} $ data with an exponential decay to extract $\alpha$. We then fix $\alpha$ and fit the $2 \rightarrow 0$ data with the full rate equation model, and extract $\beta '$. The results of these two fits are displayed in Fig.\,\ref{fig:Fig2}. The initial atom number $N(0)$ is left as a free parameter, to take into account losses happening already during the first \SI{500}{\micro s}. This effect is negligible for the data in Fig.\,\ref{fig:Fig2} but becomes more important for datasets closer to resonance. We repeat the measurement for different detunings on the red side of the resonance. The results are displayed in Fig.\,\ref{fig:Fig3}. The two-body loss rate rises from around 200 atoms/s at $\Delta = -2\,\Gamma$ to reach a maximum of $\approx 600$ atoms/s at around $-0.7\,\Gamma$. It then decreases again closer to resonance. In Fig.\,\ref{fig:Fig3} we also plot $\alpha$ versus detuning. It stays below 40 atoms/s for all the parameters explored. \par
% \footnote{Our precision on the determination of $\alpha$ is limited by the observation time $T$, which is much smaller than the one-atom lifetime. Since our focus is on $\beta '$, we choose $T=$ \SI{15}{\milli}s, which is suitable to observe the LACs dynamics}. 

\textit{Monte-Carlo simulations -} To model the data, we perform semi-classical Monte Carlo simulations of the two-body dynamics in the trap, similarly to previous works \cite{Pa25, Gr26}. Briefly, we integrate the dynamics of 2 atoms in a Gaussian potential subject to driving light with detuning $\Delta$ and saturation parameter $s$. The two atoms start with velocities drawn from two different Boltzmann distributions with temperatures $T_1 =$ \SI{6}{\micro K} and $T_2 =$ \SI{30}{\micro K}, as measured in the experiment. When one atom gets excited by the laser, the two atoms interact through the dipole-dipole potential $V_{\text{dd}} = \pm\frac{3}{4}\hbar\Gamma / (kr)^3$, with $k=2\pi/\lambda$, $r=|\bf{r}_1-\bf{r}_2|$ the distance between the 2 atoms, and the sign corresponds to the repulsive/attractive branches of the molecular potential. Following the Gallagher-Pritchard prescription \cite{Ga89}, the excitation events are drawn from the steady-state excitation rate. During a collision through the attractive state, the atoms gain some energy $\Delta E$ before de-exciting to the ground state, as sketched in Fig.\,\ref{fig:Fig1}(b). If the atom's total energy (kinetic plus trap) is larger than zero, it is removed. We repeat the simulation 300 times for different initial conditions, and we compute the mean atom number $\langle N \rangle$ versus illumination time, from which we extract the 2-body loss rate $\beta '$ as for the experimental data, see Supplemental Material \cite{SM}. \par

\textit{Effect of Doppler cooling -} First, we note that the model based on the dipolar interaction alone, gray band in Fig.\,\ref{fig:Fig3}, does not describe the data even qualitatively. The simulated $\beta '$ is systematically lower than the experimental values, and does not show any maximum. The reason for this discrepancy is that the driving beam not only induces LACs, but also modifies the temperature of the two atoms through Doppler cooling, affecting the mean interparticle separation during the illumination time. The two- and one-body light-induced effects should then be taken into account simultaneously in the simulations \cite{Gr26}. We do that by including the momentum kicks due to photon recoil at the excitation and de-excitation steps, see Supplemental Material \cite{SM}. Doppler cooling makes the atoms thermalize in a few ms, usually reducing the mean interparticle distance and therefore enhancing the two-body loss rate. Closer to resonance, the equilibrium temperature is larger, and the net effect is to increase the interparticle distance. As a consequence, the 2-body loss rate gets smaller close to resonance, and has a maximum at around $\Delta \approx -0.7$ $\Gamma$ as in the experimental data. We experimentally checked the effect of the LAC beam on the temperature \cite{SM}. After inclusion of the recoil kicks, the Monte Carlo simulations display the same qualitative behavior as the experimental data, but still overestimate them by a factor $\approx 1.5$ in the full detuning range, see the blue curve in Fig.\,\ref{fig:Fig3}. A similar overestimation was reported for a dysprosium MOT \cite{Dr17}. \par
\textit{Superradiant excitations -} So far, the model treats the atoms as independent emitters, as only one of them is excited at a time, and each excitation decays with the natural linewidth $\Gamma$. This corresponds, with minor modifications, to the model presented in \cite{Gr26}. However, the correct eigenstates of the atom-light system with one excitation are the symmetric and antisymmetric superpositions $\ket{\pm} = (\ket{eg}\pm\ket{ge})/\sqrt{2}$, in which the two atoms equally share the excitation. Interference in the absorption and emission processes modifies both the excitation rate and the effective linewidth of the molecular states \cite{Fi02}. They are both suppressed for the subradiant state $\ket{-}$ and enhanced for the superradiant one $\ket{+}$, as $\Omega^2_{\pm} = \Omega^2(1\pm\cos{\mathbf{k}_L\cdot \mathbf{r}})$ and $\Gamma_{\pm} = \Gamma \pm \Gamma_{12}(kr)$, with $\Omega$ the Rabi frequency, $\Omega^2 = s\Gamma^2/2$, and $\Gamma_{12}(kr)$ the imaginary part of the dipole-dipole interaction, see Supplemental Material \cite{SM}. In the limit of small distances with respect to the transition wavelength, $k r \ll 1$, one gets the Dicke result \cite{Di54} of $\Gamma_+ = 2\Gamma$, $\Gamma_- = 0$ and only the superradiant state coupled to light, $\Omega^2_+ = 2\Omega^2$, $\Omega^2_-=0$. This limit corresponds also to the original Gallagher-Pritchard model \cite{Ga89}. Here we instead include both the superradiant and subradiant states, and the corresponding space-dependent interference terms. With our parameters, most of the excitations happen at large distances where the collective effects do not play a role, but importantly almost all the excitations \emph{leading to a loss} happen instead at short distances, where the interference terms are important. Excitations to the superradiant state tend to decrease the loss rate, since $\Gamma_+>\Gamma$ and the atoms feel the dipole interaction for a shorter time; the subradiant state, on the other hand, has the opposite effect, as $\Gamma_-<\Gamma$. However, the coupling to the subradiant state is suppressed while that to the superradiant one is enhanced. We find that the superradiant channel, being much more strongly populated, outweighs the subradiant one, and the net effect is to lower $\beta'$.  By including the superradiant nature of the excitation process, we finally obtain quantitative agreement with the data without adjustable parameters, see the red curve in Fig.\,\ref{fig:Fig3}. The success of the superradiant model indicates the importance of collective effects in the LACs dynamics on narrow-line transitions. \par

\begin{figure}
    \centering
    \includegraphics[width=1\linewidth]{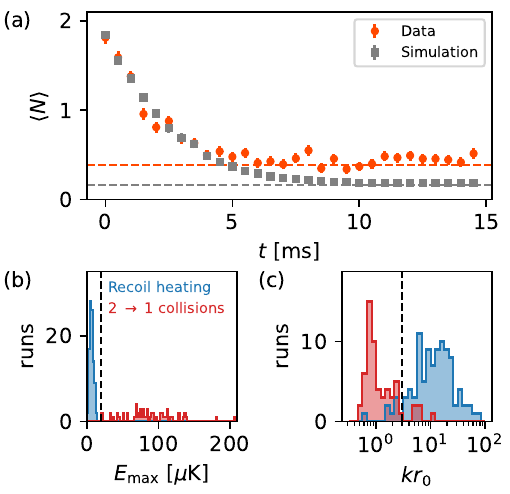}
    \caption{Events ending with 1 atom. a) Without final post-selection, we observe a significant fraction of atoms surviving the 15 ms LACs pulse, both in the experiment (red) and in the simulation (gray). Here, $\Delta = -1.2\,\Gamma$. The dashed lines show the fitted final atom number $N_f$. b) Histogram of the number of runs ending up with 1 atom in the simulation, versus the maximum released energy $E_\text{max}$ per atom in each run. The threshold $E_{\text{max}}=$ \SI{20}{\micro K} (vertical dashed line) separates the recoil-heating losses (blue) from LACs $2\rightarrow 1$ losses (red). c) Histogram of the interparticle separation $kr_0$ just before the release of $E_\text{max}$. The vertical dashed line is $kr_0 =3$.}
    \label{fig:Fig4}
\end{figure}

\textit{$2\rightarrow1$ collisions -} So far we have discussed collisions in which both atoms get lost ($2 \rightarrow 0$), which are the dominant ones on the red side of the resonance. There is however strong interest in collisions leading to the loss of only one atom ($2 \rightarrow 1$), as they increase the loading probability well above 50 \%. They become dominant on the blue side of the resonance \cite{Gr10, Le15, Br19, Je22, Mu25}, but they have been observed also on the red side \cite{So13, Zh26}. A mechanism for red-detuned $2 \rightarrow 1$ collisions is present even for a simple 2-level system as in our case, and relies on asymmetric energy exchanges between the two atoms \cite{So13}. The energy gains of the two atoms $\Delta E_{1,2}$ after the collision are equal in the center-of-mass (CM) frame ($\Delta E_1^{\text{CM}} = \Delta E_2^{\text{CM}}$), but in the lab frame there is a difference $\Delta E_1^{\text{Lab}}-\Delta E_2^{\text{Lab}} = m \mathbf{V}_{\text{CM}}\cdot(\mathbf{u'}-\mathbf{u})$, with $\mathbf{V}_{\text{CM}}$ the CM velocity, $\mathbf{u'}$ and $\mathbf{u}$ the relative velocities after and before the collision, and $m$ the mass of the atoms. The asymmetric term can lead to the loss of only one of the two atoms. \par
We observe a significant fraction of events ending with one atom both in the experiment and in the simulations, as testified by the non-zero final atom number $N_f = \langle N \rangle$ (\SI{15}{\milli s}), see Fig.\,\ref{fig:Fig4}(a) and Supplemental Material \cite{SM}. Unlike the plot in Fig.\,\ref{fig:Fig2}, we do not post-select on the final populations in Image 2, allowing all events $2 \rightarrow \{1,0\}$. From the simulations, in which the runs ending with 1 atom are $16\,\%$ of the total, we identify two different phenomena contributing to this effect. The first is a standard one-body loss due to recoil heating, dominated by the tails of the Boltzmann distribution of the hot atom. It happens in the first few ms. Once the hot atom is lost, the cold atom survives with high probability. The second contribution comes instead from genuine $2 \rightarrow 1$ collisions. To confirm this, in Fig.\,\ref{fig:Fig4}(b) we plot the histogram of the maximum energy kick $E_{\text{max}}$ per atom in each simulation run. The histogram separates the two groups: small energy kicks ($E_{\text{max}}<$ \SI{20}{\micro K}) for recoil-heating losses, larger energy kicks for $2\rightarrow1$ collisions. The first group accounts for $63\,\%$ of runs ending with 1 atom, while the second accounts for the remaining $37\,\%$. The two groups also differ in the particle separation $kr_0$ just before the largest-energy collision. For recoil-heating losses, $kr_0$ is, on average, large, in a region where the dipole-dipole interaction has no effect. On the other hand, $2 \rightarrow 1$ collisions occur mainly for $kr_0<3$, as they are induced by the dipole-dipole interaction. Based on these considerations, we estimate the fraction of genuine $2\rightarrow1$ LACs over all runs to be $p \approx 6\,\%$. Therefore, they do not appreciably enhance the loading in the tweezer: $P_1 =1/(2-p) \approx 51.5\,\%$ \cite{Gr10}.\par

\textit{Conclusions -} We have characterized red-detuned LACs between two dysprosium atoms in a tweezer array. By isolating a closed two-level transition and merging exactly two atoms in the same trap, we realized a controlled platform to compare experimental data with numerical models. We found that the two-body loss rate peaks at $\Delta \approx -0.7\,\Gamma$, as a result of the interplay between LACs and Doppler cooling. Quantitative agreement with the data requires accounting for the superradiant and subradiant nature of the excited pair states, since loss-inducing collisions occur at interatomic distances below the reduced wavelength. A quantitative description of light-assisted collisions will be useful for the development of neutral atom platforms. The methods we developed can be used to characterize controlled light-matter interactions for even narrower transitions \cite{Bi25}, and to explore the possibility of enhanced loading for lanthanides, for example with multi-level excitation schemes on the blue-detuning side \cite{Je22, Mu25}. Moreover, our system is well suited for observing collective light scattering of a few emitters in the near-field regime \cite{Lu26}. In this direction, our protocol can be generalised to merge $N>2$ atoms in the same trap and increase the density of emitters. \par
\begin{acknowledgments}
\textit{Acknowledgements -} This project has received funding by the Agence Nationale de la Recherche (ANR-22-PETQ-0004 France 2030, project QuBitAF), by the European Union (ERC StG CORSAIR,  101039361, ERC AdG ATARAXIA 101018511), and the Horizon Europe programme HORIZON-CL4- 2022-QUANTUM-02-SGA (project 101113690 PASQuanS2.1). G.B. acknowledges support from the European Union’s Horizon Europe research and innovation programme under the Marie Skłodowska-Curie grant agreement No. 101204101. We used Claude Opus 5.5 while developing the numerical code for the Monte Carlo simulations.
\end{acknowledgments}

\bibliography{biblio}

\clearpage
\begin{center}
  \textbf{\large Supplemental Material}
\end{center}

% Number figures, tables, equations and sections as S1, S2, ...
\setcounter{figure}{0}
\setcounter{table}{0}
\setcounter{equation}{0}
\setcounter{section}{0}
\renewcommand{\thefigure}{S\arabic{figure}}
\renewcommand{\thetable}{S\arabic{table}}
\renewcommand{\theequation}{S\arabic{equation}}
\renewcommand{\thesection}{S\Roman{section}}

\section{Monte Carlo simulations}\label{app:simulations}

Our simulations start with 2 atoms in a gaussian trap with depth $U =$ \SI{120}{\micro K} and trap frequencies $(\omega_x, \omega_y, \omega_z) = 2\pi \times (50, 50, 10)$ kHz. The initial position and velocity of each atom are sampled from a Boltzmann distribution with temperatures $T_1 =$ \SI{6}{\micro K} and  $T_2 =$ \SI{30}{\micro K}. In the experiment, we measure these two temperatures independently for atoms in array 1 and array 2 after transfer, and we assume that they stay the same when merging two atoms in the same trap. We then integrate the equations of motion  $\ddot{\mathbf{r}}_i = \mathbf{F}_i/m$, where $\mathbf{F}_i = \mathbf{F}_{\text{trap}_i}$ if no excitation is present and $\mathbf{F}_i = \mathbf{F}_{\text{trap}_i} + \mathbf{F}_{{\text{dd}}_i}$ if one excitation is present, with $\mathbf{F}_{\text{trap}} = -\nabla V_{\text{trap}}$ and $\mathbf{F}_{\text{dd}} = -\nabla V_{\text{dd}}$ the forces due to the Gaussian trapping potential and dipolar interaction, respectively. For the dipolar interaction we use $V_{\text{dd}} = \pm\frac{3}{4}\hbar\Gamma / (kr)^3$, neglecting the far-field contributions $\sim r^{-2}$ and $\sim r^{-1}$ and the angular dependence, an approximation usually used for LACs \cite{Ga89, Fu12}, also with lanthanides \cite{Dr17, Gr26}. We draw excitation events from a Poisson distribution, where the excitation rate depends on the atomic positions and velocities through the dipolar interaction and Doppler shift. For one atom moving at velocity $\mathbf{v}$ and with separation $r$ from the second atom, the rate is
\begin{equation}\label{eq:rate}
    R_b(r,\mathbf{v}) = \frac{\Omega^2_b/\Gamma_b}{1+2\Omega^2_b/\Gamma_b^2+4(\Delta+\epsilon_b|V_{\text{dd}}(r)|/\hbar-\mathbf{k}_L\cdot \mathbf{v})^2/\Gamma_b^2},
\end{equation}
where $b=\{a,r\}$ refers to the attractive or repulsive molecular branch, and $\epsilon_a=1$, $\epsilon_r = -1$. With a red detuning $\Delta<0$, the attractive potential is closer to resonance than the repulsive one, see Fig.\,\ref{fig:Fig1}(b). The separation for which the dipolar interaction is exactly compensated by the detuning, $\hbar|\Delta| = |V_{dd}(r)|$, is called the Condon radius, and reads $R_c = \frac{1}{k}(\frac{3\Gamma}{4|\Delta|})^\frac{1}{3}$. Over our detuning range, $kR_c \sim 0.7 -1.2$. The excitation is then spontaneously emitted after a time $\tau$ drawn from an exponential distribution $\Gamma_b\text{exp}(-\Gamma_b\tau)$. To take into account the Doppler cooling, we apply the momentum kick due to photon recoil at the excitation and de-excitation steps. When one atom gets excited, its velocity is updated $\mathbf{v} \rightarrow \mathbf{v}+\hbar \mathbf{k}_L/m$, with $\mathbf{k}_L$ the laser wavevector. After emission, instead, $\mathbf{v} \rightarrow \mathbf{v} - \hbar \mathbf{k}_S/m$, with $\mathbf{k}_S = |\mathbf{k}_L|\hat{\mathbf{u}}$, with $\hat{\mathbf{u}}$ a random direction sampled from the $\sigma^-$ emission pattern. At each time step, each atom is either kept or lost depending on whether its total energy $\mathbf{v}_i^2/2m+V_{\text{trap}}(\mathbf{r}_i)$ is smaller or larger than zero, respectively. If only one atom is lost, the second one keeps scattering photons at the bare single-atom rate. The atoms are considered lost also if they reach a minimum interparticle distance $r_{\text{HC}}$. Physically, this hard-core region is where short-range inelastic losses, not described by our single-potential model, occur, as in the Gallagher-Pritchard model \cite{Ga89, We99}. In particular, we expect spin-changing inelastic collisions to play a role: at $B=$ \SI{3.5}{\gauss}, the Zeeman energy is $\approx$ \SI{300}{\micro K}, a factor 2.5 larger than the trap depth. For $r <$ \SI{20}{\nano m}, the dipolar interaction is larger than the Zeeman energy, and spin-changing inelastic collisions become possible. In our simulations, we observed that the loss rate increases with $r_{\text{HC}}$ and eventually reaches a plateau for $r_{\text{HC}} \leq $ \SI{10}{\nano m}. Indeed, when we set a too large $r_{\text{HC}}$, we overestimate the fraction of hard-core collisions, as well as $\beta '$; on the other hand, once the plateau is reached, the exact value of $r_{\text{HC}}$ doesn't matter anymore, as every couple reaching such a separation always falls further in. In our simulations, we use $r_{\text{HC}} = 10$ nm. \par
The independent and collective models differ mainly in the couplings $\Omega_b$ and linewidths $\Gamma_b$ of the molecular states. Moreover, they treat the recoil kicks and the Doppler shift entering the excitation rate in Eq.\,\eqref{eq:rate} differently. First, we discuss the independent model, corresponding to the blue band in Fig.\,\ref{fig:Fig3}. Here, the attractive and repulsive branches have the same couplings and linewidths, $\Gamma_b = \Gamma$, $\Omega_b=\Omega = \Gamma\sqrt{s/2}$, corresponding to the single-atom case. The excitation rate of atom $i$ is $R_i = \frac{1}{2}( R_a(r,\mathbf{v}_i) + R_r(r,\mathbf{v}_i))$, and the total rate is $R_{\text{tot}}=R_1+R_2$. For large distances, $V_{\text{dd}}\rightarrow 0$ and $R_{\text{tot}}$ is the sum of two bare single-atom rates. When an excitation occurs, we have to assign it to one atom and to one molecular branch. Atom $i$ gets the excitation with probability $R_i/(R_1+R_2)$, and it also gets the recoil kicks. Once the excited atom is chosen, the excitation goes to the branch $b$ with probability $R_b(r,\mathbf{{v}_i})/(R_a(r,\mathbf{{v}_i})+R_r(r,\mathbf{{v}_i}))$. \par
Next, in the collective model, the two single-excitation states are $\ket{\pm} = (\ket{eg}\pm\ket{ge})/\sqrt{2}$, and their effective linewidth and coupling depend on the interparticle separation: $\Omega^2_{\pm} = \Omega^2(1\pm\cos{\mathbf{k}_L\cdot\mathbf{r}})$ and $\Gamma_{\pm} = \Gamma \pm \Gamma_{12}(kr)$ \cite{Fi02}. As for the dipolar potential, we consider for simplicity an isotropic collective linewidth, obtained by averaging the imaginary part of the dipole-dipole interaction over dipole orientations, giving $\Gamma_{12}(kr) = \Gamma \sin(kr)/kr$. Moreover, for each collision we calculate $\Omega^2_{\pm}$ and $\Gamma_{\pm}$ using the positions at the time of excitation, then keep them constant for the full duration of the excitation. The geometry of the collision enters anyway in the calculation of the excitation rate, as it determines which collective state is the attractive one. Calling $\theta$ the angle between the quantization axis and the interparticle separation, $\ket{+}$ is the attractive state when $|\cos(\theta)| < 1/\sqrt{3}$, giving $\Gamma_a = \Gamma_+$, $\Gamma_r= \Gamma_-$ and $\Omega_a = \Omega_+$, $\Omega_r = \Omega_-$. Vice versa for $|\cos(\theta)| > 1/\sqrt{3}$ ($\ket{-}$ is the attractive state). We checked the effect of the full angular dependence in both the dipolar interaction $V_{\text{dd}}$ and collective linewidth $\Gamma_{12}$, and found similar results as in the isotropic case, with a slight reduction ($\approx 15\%$) of $\beta '$. The modified linewidths and couplings are the main ingredients that improve the agreement with the data, as explained in the main text. For consistency, we also adapt the recoil kicks and the Doppler shift to the collective excitation. When one excitation occurs, no specific atom is drawn. The recoil kicks are equally shared, $\mathbf{v}_i\rightarrow \mathbf{v}_i +\hbar \mathbf{k}/2m $. They affect only the center-of-mass velocity, but not the relative velocity. Also, the Doppler shift in Eq.\,\eqref{eq:rate} enters only through the center-of-mass velocity, so that the rate for each atom is $\frac{1}{2}\sum_bR_b(r,\mathbf{V}_{CM})$, and the total rate is $R_{tot} = \sum_b R_b(r,\mathbf{V}_{CM})$. However, this description is valid only at short distances. When $ kr \gg 1$, the collective model should converge towards the independent one. This happens smoothly for the linewidths ($\Gamma_{\pm}\rightarrow \Gamma$), and couplings (the two states are equally excited since $V_{\text{dd}}\rightarrow 0$ and the total coupling is $\Omega^2_++\Omega^2_-=2\Omega^2$). For the recoil kicks and the Doppler shift, however, we have to arbitrarily apply a threshold $kr_{\text{th}}$. When the collision happens at distances $> kr_{\text{th}}$, we assign the excitation to a specific atom, which gets the recoil kicks and sets the Doppler term in the scattering rate. To summarize, for the collective model the total scattering rate is 

\begin{equation}
    R_\text{tot} = \sum_{b}
\begin{cases}
R_b(r, \mathbf V_\text{CM}) & kr < kr_\text{th},\\[4pt]
\dfrac{1}{2}\displaystyle\sum_{i=1,2} R_b(r, \mathbf v_i) & \text{otherwise,}
\end{cases}
\end{equation}

In the simulations, we use $kr_\text{th} = 1.5$. Applying this threshold has small effects on the loss rate, as the Doppler shift is always a fraction of $\Gamma$ for our parameters. We have checked that changing $kr_\text{th}$ by a factor of 2 produces the same results.

\section{Fitting procedure}\label{app:fit}

\begin{figure}
    \centering
    \includegraphics[width=1\linewidth]{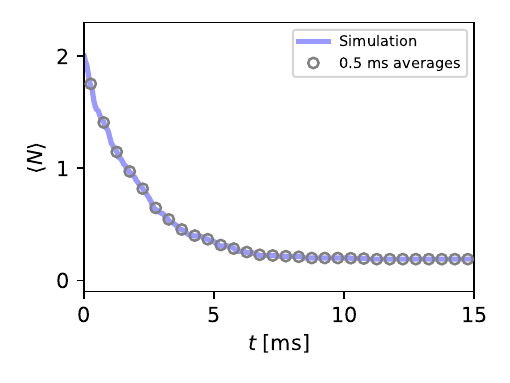}
    \caption{Fit of the numerical simulations. As in the experiment, we average the numerical data (blue, here for $\Delta = -0.84$ $\Gamma$) over 0.5 ms-long time windows (gray open points). We then fit the averaged data to extract the two-body loss rate.}
    \label{fig:app1}
\end{figure}

To compare the two-body loss rate in the experiment and in the simulations, we fit the simulated traces $\langle N \rangle$ versus time the same way as the experimental data in Fig.\,\ref{fig:Fig2}. Before performing the fit, we average the numerical data over 30 time windows of \SI{500}{\micro s} each, see Fig.\,\ref{fig:app1}. This mimics the experimental sequence, in which each data point is the average of a \SI{500}{\micro s}-long LAC pulse. In Fig.\,\ref{fig:Fig4} in the main text we plot the averaged numerical data. As for the experimental data, we first determine the one-body loss rate $\alpha$ with a simulation starting with only one atom. We then fit the two-atom simulation with the rate equation model in Eqs. \ref{Eq:rate_model}, where $\alpha$ is fixed. We add an offset $N_f$, and we let the initial atom number $N_0$ be a free parameter. In Fig. \ref{fig:Fig3}, for each saturation parameter, the simulated rates are smoothed with a cubic smoothing spline in the detuning, weighted by the fit uncertainties. 

\section{Effect of the LAC beam on temperature}\label{app:temperature}

\begin{figure}[t]
    \centering
    \includegraphics[width=\linewidth]{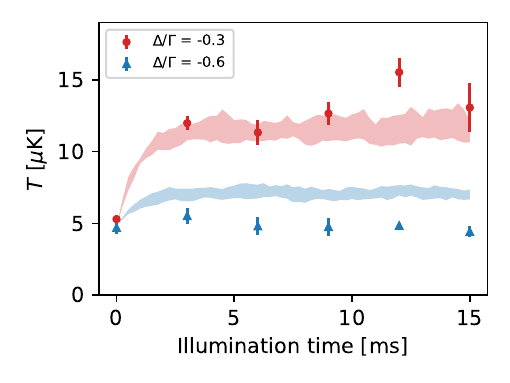}
    \caption{Temperature of a single atom from array 1 versus illumination time. Due to the Doppler effect, the atom thermalizes to the Doppler temperature in a few ms. Close to resonance ($\Delta/\Gamma = -0.3$, red circles), the atom heats up, while further from resonance ($\Delta/\Gamma = -0.6$, blue triangles) it stays cold. The bands are Monte Carlo simulations with saturation parameter $s = 1.2 \pm 0.2$.}
    \label{fig:app2}
\end{figure}

We verified the effect of the LAC beam on the temperature of a single atom for two detunings: close to the maximum of $\beta '$ ($\Delta / \Gamma = -0.6$) and closer to resonance ($\Delta / \Gamma = -0.3$). The atom starts in the static array 1. We measure temperature with a release and recapture technique. We observe, as expected, that the atom stays cold for $\Delta / \Gamma = -0.6$, while it approximately doubles its temperature closer to resonance, see Fig.\,\ref{fig:app2}. For comparison, we perform Monte Carlo simulations for the single-atom case, in which the dipolar interaction is never switched on, and only the recoil kicks after absorption and emission modify the atom's dynamics. We compute the temperature as $\langle E \rangle /3 k_\text{B}$, with $\langle E \rangle$ the mean energy of the atom. The temperature of the atoms directly affects the 2-body loss rate as it changes the mean interparticle distance.

\section{Final atom number}\label{app:final_atom}

\begin{figure}[b!]
    \centering   \includegraphics[width=\linewidth]{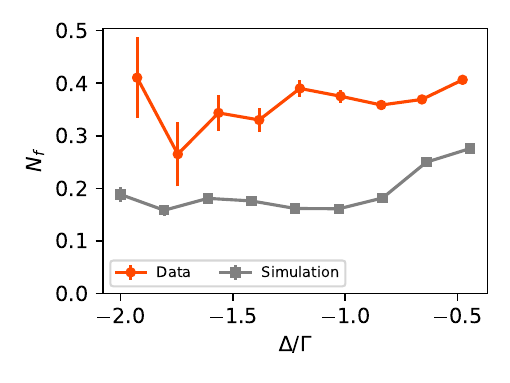}
    \caption{Average final number of atoms $N_f$ after \SI{15}{\milli s} of LACs, versus detuning.}
    \label{fig:app3}
\end{figure}

In Fig.\,\ref{fig:app3}, we plot the average final atom number $N_f$ versus $\Delta$, both for the experiment and the simulations, fitted as in Fig.\,\ref{fig:Fig4} in the main text. In the experimental data, $N_f$ is around a factor of 2 larger than the simulations, a discrepancy almost independent of detuning. We attribute it to merging errors, i.e. Image 1 detects 2 atoms before merging, but only 1 is loaded and can survive until the end of the sequence with high probability. Although we calibrated a large transfer fidelity, small fluctuations in the relative position of the objectives can degrade it, especially during long data-taking measurements.

\end{document}